\documentclass[sigconf]{acmart}

\usepackage{amsmath}
\usepackage{booktabs}
\usepackage{multirow}
\usepackage{array}
\usepackage{tikz}
\usepackage{xspace}
\usepackage{graphicx}
\usetikzlibrary{arrows.meta,positioning,shapes.geometric,fit,calc}

\AtBeginDocument{}

\copyrightyear{2026}
\acmYear{2026}
\setcopyright{cc}
\setcctype{by}
\acmConference[ICAIF '26]{7th ACM International Conference on AI in Finance}{November 14--17, 2026}{Milan, AA, Italy}
\acmBooktitle{7th ACM International Conference on AI in Finance (ICAIF '26), November 14--17, 2026, Milan, AA, Italy}
\acmDOI{10.1145/3858063.3858697}
\acmISBN{979-8-4007-3087-0/2026/11}

\newcommand{\model}{\textsc{FNUG}\xspace}
\newcommand{\ls}{\textsc{LS\allowbreak Delta\allowbreak Vega}\xspace}

\newcommand{\CVaR}{\mathrm{CVaR}}
\newcommand{\VaR}{\mathrm{VaR}}
\newcommand{\TC}{\mathrm{TC}}
\newcommand{\RR}{\mathbb{R}}

\begin{document}

\title[FNUG for Option Hedge Sets]{FNUG: Factor-Neutral Update Gating\texorpdfstring{\\}{ }for Anchored Option Hedging}
\author{Tenghan Zhong}
\affiliation{%
  \institution{University of Southern California}
  \city{Los Angeles}
  \state{California}
  \country{USA}}
\email{tenghanz@usc.edu}

\author{Yuxuan Ouyang}
\affiliation{%
  \institution{Georgia Institute of Technology}
  \city{Atlanta}
  \state{Georgia}
  \country{USA}}
\email{youyang63@gatech.edu}

\author{Keyuan Wu}
\affiliation{%
  \institution{Shanghai Jiao Tong University}
  \city{Shanghai}
  \country{China}}
\email{keyuanwu@sjtu.edu.cn}

\renewcommand{\shortauthors}{Zhong, Ouyang, and Wu}

\begin{abstract}
Daily option chains contain rich cross-sectional information, but classical
delta-vega hedges summarize the market through only a few local sensitivities.
Neural policies can exploit the broader quote set, but unconstrained policies
may overtrade and depart from classical delta-vega controls. We propose Factor-Neutral Update Gating (\model), which learns controlled hedge-set updates around a least-squares delta-vega
hedge (\ls) from irregular sets of observed option-chain quotes. The learned quote-set state enters only through
a bounded adjustment, projected toward the delta-vega null space and scaled by
a trust gate. The objective penalizes both tail loss and anchor-relative
underperformance, keeping the learned update accountable to the classical
hedge.

We evaluate \model on daily S\&P 500 Index (SPX) option data from 2018--2025,
using observed marks, spreads, and transaction costs across three liability
families, cost levels, and random seeds. In the primary at-the-money (ATM) call setting, \model reduces
CVaR$_{95}$ relative to \ls by 16.9\%, a gain that remains significant under
a paired moving-block bootstrap. The same bootstrap test supports improvement
over the plain anchored-residual \textsc{QiaoResidual-LS} baseline. Across all
27 liability-cost-seed settings, \model has lower CVaR$_{95}$ than \ls. Against the strongest fixed implied-volatility
(IV) grid comparator, \textsc{IVGrid-HedgeSet}, \model has lower CVaR$_{95}$ in
22/27 matched evaluations, with an average CVaR$_{95}$ difference of $-0.0064$ across matched settings. In the primary setting, \model also has lower trading cost and turnover
than \textsc{IVGrid-HedgeSet}. Overall, the results support factor-neutral gated updating as a way to
reduce hedging tail risk without relaxing
classical delta-vega control.
\end{abstract}



\maketitle

\section{Introduction}

Option hedging is a sequential control problem under noisy market state
information, limited liquidity, and transaction costs
\cite{leland1985transaction,whalleywilmott1997}. Classical delta and
delta-vega hedges are stable and interpretable, but they summarize the option
market through only a few local sensitivities. Deep hedging methods can
condition on richer market states and optimize nonlinear risk measures
directly, but unconstrained neural hedges may overtrade or depart from the risk
discipline of a classical delta-vega hedge. This tension is particularly
relevant in historical option-chain data, where observed bid-ask spreads make
excessive trading costly and the available contracts vary across dates.

Historical option-chain data also pose a coupled representation problem: the
market state is an irregular set of quotes, while the hedge instruments form a
variable action set. A common approach regularizes the cross section by
interpolating an implied-volatility (IV) surface onto a fixed grid or
compressing it into a small set of surface features
\cite{gatheraljacquier2014svi,francois2025ivsurface}. These representations make
the state tractable, but they do not by themselves control how a learned policy
deviates from a classical hedge. Conversely, trading restrictions and
Conditional Value-at-Risk (CVaR) objectives control trading activity and tail
risk \cite{imaki2023ntbn,godin2016cvar}, but do not by themselves determine how
information from an irregular quote set should enter a multi-instrument hedge.
Together, these advances leave open whether a learned policy can use irregular
option-chain information to improve a classical hedge without sacrificing
trading discipline or tail-risk control.

We address this gap with \model, short for Factor-Neutral Update Gating. Its
central design separates classical risk control from learned policy improvement.
The deterministic least-squares delta-vega hedge (\ls) targets first-order risk
matching over the instruments available on each date, while the learned branch
uses the encoded quote cross section to propose a bounded update.
Factor-neutral projection suppresses the update's delta-vega exposure, and a
trust gate controls how much is executed. Since the anchor remains active at every rebalance,
the policy reverts exactly to \ls when the update is suppressed. The
anchor-relative objective further penalizes updates that worsen tail
outcomes on the same historical episodes. In this way, \model casts deep
hedging as controlled improvement of a classical hedge rather than
unrestricted policy learning.

Our contributions are as follows.
\begin{itemize}
    \item We formulate option hedging from quote sets to hedge sets: an
    irregular daily option chain defines the market state, and the hedge
    instruments selected at episode start define the action space.
    This lets the policy condition on observed quotes without first imposing a
    fixed IV grid.
    \item We develop \model, an architecture for factor-neutral gated updates that
    separates classical Greek hedging from learned hedge-set adjustment. The deterministic \ls
    anchor controls delta and vega, while the neural branch uses option-chain
    information to propose bounded updates that approximately preserve these
    exposures. Training penalizes both tail loss and
    underperformance relative to the anchor on the same episodes, making
    improvement over the classical hedge an explicit learning target.
    \item We provide an exact-contract, quote-marked SPX evaluation across
    liabilities, transaction costs, and random seeds.
    \model lowers CVaR$_{95}$ relative to \ls in all 27 settings and has lower
    CVaR$_{95}$ than \textsc{IVGrid-HedgeSet} in 22 of 27 matched settings.
    In the primary ATM-call setting, paired moving-block bootstrap supports gains
    over \ls and \textsc{QiaoResidual-LS}.
\end{itemize}

\section{Related Work}

\paragraph{Deep hedging and data-driven hedge construction.}
Deep hedging formulates hedging under market frictions as direct optimization
of a neural trading policy under a chosen risk measure
\cite{buehler2019deephedging}. Empirical studies learn hedges directly from
historical option data \cite{rufwang2022hedging,mikkila2023empirical},
where missing contract quotes and valuation choices can affect the losses
used for evaluation \cite{zhongwu2026marking}. Multi-option extensions
use options themselves as hedge instruments
\cite{hirano2023nested}; other variants change the policy architecture or add interpretability \cite{tong2023sigformer,faloughi2025protohedge}. A complementary data-driven
approach combines learned market scenarios with a separate optimization layer:
Cont and Vuleti{\'c} use a conditional generative model to compute hedge
ratios, select instruments, and incorporate transaction costs
\cite{cont2025generative}. Classical models have also been used to initialize
or supervise learned hedges from market data
\cite{nian2021sequential,jiang2025imitation}. A close residual-learning
precedent is Qiao and Wan, who learn a correction around the Black--Scholes
delta rather than relearning the full hedge \cite{qiao2024residual}. Compared
with this single-underlying, one-step residual formulation, \model uses a multi-instrument \ls delta-vega anchor and evaluates
factor-neutral hedge-set updates by their episode-level excess risk relative to
that anchor.

\paragraph{Option-market representations.}
A common way to make option cross sections tractable is to convert irregular
quotes into structured implied-volatility surfaces or low-dimensional state
variables. Classical surface parameterizations such as SVI and SSVI provide
structured IV representations \cite{gatheraljacquier2014svi}. Neural-SDE models
learn arbitrage-aware low-dimensional dynamics of the option book and derive
hedges from the resulting state representation \cite{cohen2023neuralsde}. More
directly related to our fixed-grid comparator, recent deep hedging methods use
IV-surface states with multiple hedge instruments and transaction costs
\cite{francois2025ivsurface}. Operator Deep Smoothing also starts from
irregular quote configurations but maps them to smooth IV surfaces
\cite{wiedemann2025operator}. These approaches impose a structured market representation before the hedge
decision, using fitted factors, grids, or surface states. Deep Sets and Set
Transformers instead provide permutation-invariant architectures for
variable-size observations \cite{zaheer2017deepsets,lee2019settransformer}.
\model uses this machinery for the hedge decision itself: the policy state is
learned directly from the observed quote set, while surface-shape penalties
regularize the representation without replacing the chain by a fitted surface
or fixed grid.

\paragraph{Trading and tail-risk controls.}
With proportional transaction costs, classical control models produce no-trade
regions around frictionless hedge positions
\cite{davis1993transaction,whalleywilmott1997}. The No-Transaction Band
Network brings this prior into neural hedging architectures
\cite{imaki2023ntbn}. CVaR is a coherent risk measure for adverse loss tails
\cite{rockafellar2000cvar,acerbi2002coherence}, and Godin studies dynamic CVaR
hedging directly under transaction costs \cite{godin2016cvar}. Recent distributional reinforcement-learning methods
also target gamma-vega hedging and extreme loss quantiles
\cite{cao2023gamma,malekzadeh2024exdrl}. \model uses CVaR in a different role:
the objective penalizes tail loss and same-episode underperformance relative
to an explicit \ls anchor, while the update channel is separately constrained
to keep delta-vega exposure small.

\section{Historical Hedging Setup}
\label{sec:setup}

\paragraph{Quote-set state.}
On each trading day $t$, the option market is observed as an irregular quote set $Q_t=\{x_{t,i}\}_{i=1}^{N_t}$, where $N_t$ is the number of available quotes and $x_{t,i}$ is the feature vector of quote $i$. Each feature vector contains log-moneyness $k_{t,i}=\log(K_{t,i}/F_{t,i})$, time-to-maturity $\tau_{t,i}$, option type, total implied variance $w_{t,i}=\tau_{t,i}\sigma_{t,i}^2$, bid and ask quotes, relative spread, and liquidity features. Here $K_{t,i}$ is the strike, $F_{t,i}$ is the same-day forward to expiration, and $\sigma_{t,i}$ is the Black--Scholes implied volatility. A Set Transformer encoder with parameters $\theta$ (64-dimensional quote embeddings, two induced-attention blocks, 32 inducing points, four heads, and multihead-attention pooling) maps the set to $z_t=f_\theta(Q_t)\in\RR^{d_z}$, where $d_z$ is the latent dimension.
Encoder--decoder training on 2018--2021 quote sets combines quote
reconstruction, masked quote recovery, bid-ask coverage, and
calendar/butterfly penalties, followed by fine-tuning for short-horizon
volatility and stress prediction. Forecast targets crossing split boundaries
are discarded. The encoder is selected by 2022 validation forecast loss and
frozen before test-state extraction; policy normalizers use training episodes
only, and decoder outputs are not used in the hedging backtest.

\paragraph{Episode and action set.}
Episodes have horizon $H$ and are locally indexed by $t=0,\ldots,H$, with observed liability midpoint marks $L_t$. At episode start, a rule selects up to $M$ hedge instruments $\mathcal{H}$
from the option chain, including the underlying and liquid options or
straddles. A straddle coordinate represents a paired call-plus-put position; its midpoint, half-spread, delta, and vega are the sums of the two legs. At active rebalances $t=0,\ldots,H-1$, $P_t\in\RR^M$ collects option-instrument midpoint marks and the underlying close, and the policy chooses positions $q_t\in\RR^M$; $P_H$ contains terminal marks for revaluation and liquidation. The underlying leg is a stylized liquid index exposure marked to the SPX close, with proportional cost but no quoted half-spread. If fewer than $M$ instruments are selected, an availability mask
$v_t\in\{0,1\}^M$ zeros padded positions and transaction costs.

\paragraph{Quote-marked P\&L and evaluation metrics.}
Set $q_{-1}=0$ before the episode and set $q_H=0$ for terminal liquidation. For $t=0,\ldots,H$, let $d_t=q_t-q_{t-1}$ be the trade vector. Let $h_{t,j}$ be the observed half-spread of hedge instrument $j$ at time $t$, with $h_{t,j}=0$ for the underlying, and let $\kappa$ be the proportional transaction cost rate.

\begin{samepage}
\noindent The trading cost $\TC_t$ is
\begin{equation}
    \TC_t
    =
    \sum_{j=1}^{M}
    |d_{t,j}|\left(\kappa |P_{t,j}|+h_{t,j}\right).
\end{equation}
\end{samepage}
For $t=H$, this formula charges the cost of closing the terminal hedge position. For a short position of one unit in the liability, the terminal episode P\&L is
\begin{equation}
    \Pi(q)=\sum_{t=0}^{H-1} q_t^\top(P_{t+1}-P_t)
    -\sum_{t=0}^{H-1}(L_{t+1}-L_t)-\sum_{t=0}^{H}\TC_t.
\end{equation}
Let $\bar L_0=\max\{L_0,1\}$. The normalized loss is $\ell(q)=-\Pi(q)/\bar L_0$, and normalized transaction-cost terms use the same scale.
Episode turnover is $\sum_{t=0}^{H}\|q_t-q_{t-1}\|_1$, using $q_H=0$ for
terminal liquidation. We track mean normalized loss, CVaR$_{95}$, CVaR$_{99}$,
worst-regime CVaR$_{95}$, transaction cost, and turnover. Throughout, $\CVaR_{95}$ and
$\CVaR_{99}$ denote empirical upper-tail CVaR of normalized loss at the 95\% and
99\% confidence levels, respectively. For $\alpha\in(0,1)$ and a finite sample
$X$ of normalized losses, let
$q_\alpha=\operatorname{quantile}_\alpha(X)$; $\CVaR_\alpha(X)$ averages the
observations $x\in X$ satisfying $x\ge q_\alpha$. The corresponding
Value-at-Risk (VaR) quantile is denoted by $\VaR_{95}$. For episode $n$, let
$\ell_n$ denote its normalized loss and let $c_n\in\{1,\ldots,G\}$ denote its
regime label. Worst-regime CVaR$_\alpha$ is
$\mathrm{WCVaR}_\alpha(\ell)=\max_{g=1,\ldots,G}
\CVaR_\alpha(\{\ell_n:c_n=g\})$.

\paragraph{Regimes.}
Regime labels define groups for worst-regime CVaR$_{95}$ in validation
selection and test reporting; this metric tests whether tail-risk gains persist in stressed
states rather than only in benign periods. They use market features available at episode start: Cboe Volatility Index (VIX), Cboe S\&P 500 3-Month Volatility
Index (VXV), at-the-money implied volatility (ATM IV), short IV, skew magnitude,
term-slope magnitude, 5-day and 21-day backward realized volatility, downside
semivolatility, and quote sparsity, measured as negative quote density. We construct $G=3$ regimes by centering these features at training-split medians, scaling by training-split standard deviations, forming a weighted stress score, and applying train-split score tertile cutpoints to validation and test episodes. The stress score uses fixed weights that emphasize volatility,
skew, realized-volatility, and quote-sparsity stress indicators; in the listed
feature order, the weights are 1.0, 0.8, 1.0, 0.7, 0.8, 0.5, 0.8, 0.8, 0.7,
and 0.35. The weights and tertile cutpoints are fixed before validation and
test evaluation.

\section{Method: Factor-Neutral Update Gating}
\label{sec:method}

\begin{figure*}[htp]
\centering
\begin{tikzpicture}[
  >={Stealth[scale=1.0]},
  font=\footnotesize,
  block/.style={rectangle, rounded corners=3pt, draw, line width=0.5pt,
                inner sep=5pt, align=center, minimum height=0.95cm},
  blueblock/.style={block, fill=blue!10, draw=blue!65!black},
  tealblock/.style={block, fill=teal!12, draw=teal!55!black},
  amberblock/.style={block, fill=orange!12, draw=orange!65!black},
  redblock/.style={block, fill=red!8, draw=red!65!black},
  grayblock/.style={block, fill=black!4, draw=black!50},
  thicktok/.style={->, line width=1.3pt, draw=blue!65!black},
  thintok/.style={->, line width=0.75pt, draw=teal!60!black},
  graylink/.style={->, line width=0.55pt, draw=black!55},
  statefeed/.style={->, line width=1.0pt, draw=teal!60!black}
]

\node[grayblock, minimum width=2.7cm, minimum height=3.4cm] (state) at (1.35, 1.0)
  {\textbf{Market inputs}\\[6pt]
   $g_t$\\[1pt]
   {\scriptsize global state}\\[8pt]
   $\mathcal{H}, A_t, b_t$\\[1pt]
   {\scriptsize hedge set and Greeks}};

\node[blueblock, minimum width=4.4cm] (ls) at (6.8, 2.7)
  {\textbf{LS anchor}\\$q_t^{0}$: least-squares $\Delta$-$\nu$, always active};

\node[tealblock, minimum width=4.4cm] (resnet) at (6.8, 1.1)
  {\textbf{Update network}\\$u_t^{\mathrm{tar}} = s\,\tanh(\cdot)$};
\node[tealblock, minimum width=4.4cm] (proj) at (6.8, -0.1)
  {\textbf{Factor-neutral projection}\\$A_t \tilde r_t \approx 0$};
\node[tealblock, minimum width=4.4cm] (gate) at (6.8, -1.3)
  {\textbf{Trust gate}\\$\rho_t = a_t \tilde r_t,\ a_t \in [0,1]$};

\node[amberblock, minimum width=2.3cm, minimum height=1.9cm] (compose) at (11.1, 1.0)
  {\textbf{Composed}\\\textbf{hedge}\\$\bar q_t = q_t^{0} + \rho_t$\\[-1pt]
   {\scriptsize clip to $q_t$}};

\node[redblock, minimum width=2.0cm, minimum height=1.8cm] (risk) at (13.8, 1.0)
  {\textbf{Quote-marked}\\\textbf{risk}\\{\scriptsize $\CVaR(\ell^\pi)$ + excess risk}};

\draw[thicktok] (state.north east) --
  node[midway, above, font=\scriptsize, color=blue!65!black] {$\mathcal{H},A_t,b_t$}
  (ls.west);

\draw[statefeed] (state.east |- resnet.west) --
  node[midway, above, font=\scriptsize, color=teal!60!black] {global state}
  node[midway, below, font=\scriptsize, color=teal!60!black] {active instruments}
  (resnet.west);

\draw[thintok] (resnet.south) -- (proj.north);
\draw[thintok] (proj.south) -- (gate.north);

\draw[thicktok] (ls.east) -| (compose.north)
  node[pos=0.28, above=3pt, font=\small, color=blue!65!black] {$q_t^{0}$};

\draw[thintok] (gate.east) -| (compose.south)
  node[pos=0.28, above=3pt, font=\small, color=teal!60!black] {$\rho_t$};

\draw[thicktok] (compose.east) -- (risk.west);

\end{tikzpicture}
\caption{\model architecture. The \ls branch (thick blue) uses the hedge
set and delta-vega targets to compute the always-active anchor, while the neural
branch (teal) uses the global state and active instruments to produce a bounded
update through factor-neutral projection and trust gating. The two
branches form $\bar q_t=q_t^0+\rho_t$, which is clipped
to the final hedge $q_t$. The resulting policy is trained using quote-marked
$\mathrm{P\&L}$ and excess risk relative to \ls. When the gate is zero,
$\rho_t=0$; since $q_t^0$ already satisfies the position limit, the policy
reverts to \ls.}
\Description{Two-branch FNUG architecture with market inputs on the left feeding both an LSDeltaVega anchor branch and a factor-neutral gated update branch. The anchor branch uses hedge instruments and delta-vega targets. The update branch uses the global state and active instruments, passes through an update network, factor-neutral projection, and trust gate, then forms the hedge with the anchor. The hedge is clipped to position limits before quote-marked risk evaluation.}
\label{fig:architecture}
\end{figure*}
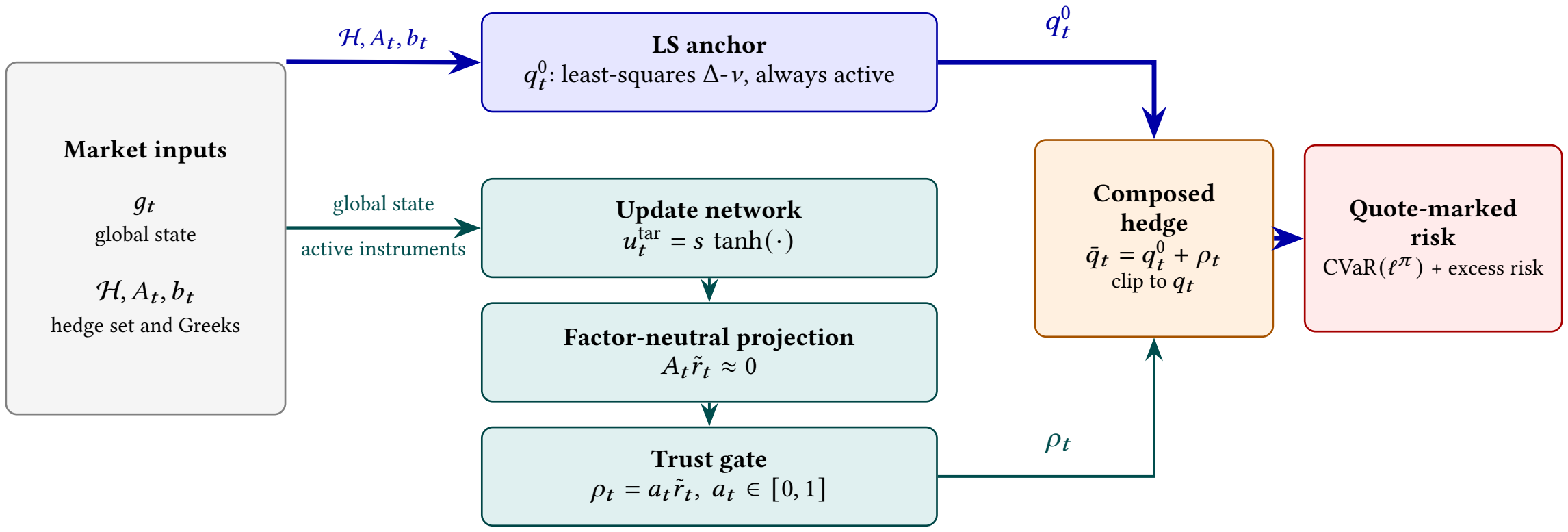

When active hedge instruments outnumber first-order Greek constraints,
delta-vega matching leaves degrees of freedom in hedge composition. \model
uses these degrees of freedom by learning a bounded near-null update around the \ls anchor. Such updates have small aggregate delta and scaled-vega exposures while
changing the maturity, skew, and liquidity mix of hedge instruments. We decompose each hedge into the anchor position $q_t^0$ and a
gated residual correction $\rho_t$; the final composition is defined in
Eq.~\eqref{eq:finalhedge}. The design operationalizes this idea by bounding the update, projecting it
toward the delta-vega null space, gating execution, and penalizing
anchor-relative underperformance.
Figure~\ref{fig:architecture} summarizes the resulting architecture.

\subsection{Least-Squares Delta-Vega Anchor}

Let $\Delta_{t,j}$ and $\nu_{t,j}$ be the delta and vega of hedge instrument $j$, and let $\Delta_t^L,\nu_t^L$ be the liability delta and vega. Define
\begin{equation}
A_t =
\begin{bmatrix}
\Delta_{t,1} & \cdots & \Delta_{t,M}\\
\nu_{t,1}/c_\nu & \cdots & \nu_{t,M}/c_\nu
\end{bmatrix},
\qquad
b_t =
\begin{bmatrix}
\Delta_t^L\\ \nu_t^L/c_\nu
\end{bmatrix},
\end{equation}
where $c_\nu>0$ is a fixed vega scale. Thus $A_t\in\RR^{2\times M}$ and $b_t\in\RR^2$. The deterministic base hedge used by all anchored policies is the clipped ridge \ls anchor
\begin{equation}
\begin{aligned}
\hat q_t^0
&=
\arg\min_{q\in\RR^M}\|A_tq-b_t\|_2^2+q^\top R_t q,\\
q_t^0
&=\operatorname{clip}(\hat q_t^0,-q_{\max},q_{\max}),
\end{aligned}
\label{eq:lsbase}
\end{equation}
where $q_{\max}>0$ is the componentwise position limit and the clipping is componentwise. Here $R_t\in\RR^{M\times M}$ is a positive definite regularization matrix containing ridge and spread-based penalties. Coordinates with $v_{t,j}=0$ are excluded from the solve and set to $q_{t,j}^0=0$.

\subsection{Policy Update and Factor-Neutral Projection}

Let $g_t$ collect the latent state $z_t$, liability descriptors, and volatility-index variables. The update network observes $g_t$ together with candidate mark, spread,
maturity, moneyness, and Greek features. The inputs also include the current
\ls anchor, the previous residual correction, and the availability mask. The
network jointly outputs $(\tilde u_t,\eta_t,\xi_t)\in\RR^{3M}$: an
unconstrained residual target, activation-band logits, and proposal-weight
logits. The target is bounded as $u_t^{\mathrm{tar}}=s\tanh(\tilde u_t)$, where $s$ is the residual scale. Two mechanisms then temper this target before projection: a learned activation band suppresses small moves from the previous residual, and coordinatewise proposal weights control movement toward the banded proposal. Let $\rho_{t-1}$ be the previous residual correction, with $\rho_{-1}=0$.
Define
\[
\omega_t=s\,\operatorname{sigmoid}(\eta_t),\qquad
m_t=\operatorname{sigmoid}(\xi_t),
\]
where $\omega_t\in[0,s]^M$ is the learned activation band,
$m_t\in[0,1]^M$ is the coordinatewise proposal weight, and $\epsilon=0.02$ is
the activation temperature. All vector nonlinearities, absolute values, signs, and clipping operations below act coordinatewise; $\odot$ denotes the Hadamard product, $\operatorname{sigmoid}(x)=(1+e^{-x})^{-1}$, and $\operatorname{softplus}(x)=\log(1+e^x)$. With $e_t=u_t^{\mathrm{tar}}-\rho_{t-1}$ and $\operatorname{sign}(0)=0$, the activated proposal is
\[
\begin{aligned}
u_t^{\mathrm{band}}
&=\operatorname{clip}\!\left(
\rho_{t-1}+\operatorname{sign}(e_t)\epsilon\,
\operatorname{softplus}\!\left(\frac{|e_t|-\omega_t}{\epsilon}\right),-s,s\right),\\
\bar u_t
&=\operatorname{clip}\!\left(
\rho_{t-1}+m_t\odot(u_t^{\mathrm{band}}-\rho_{t-1}),-s,s\right).
\end{aligned}
\]
This map attenuates small residual gaps but does not impose an exact no-trade
region; $m_t$ interpolates coordinatewise toward the activated proposal,
whereas the scalar trust gate below acts after projection. The resulting $\bar u_t$ is the pre-projection residual candidate. Before projection we set
$\bar u_t\leftarrow v_t\odot\bar u_t$ and zero unavailable columns of $A_t$,
then attenuate first-order delta-vega exposure by applying
\begin{equation}
    r_t^{\mathrm{proj}}
    =
    \left[
    I_M
    -
    A_t^\top(A_tA_t^\top+\lambda_p I_2)^{-1}A_t
    \right]\bar u_t .
\label{eq:projection}
\end{equation}
Here $I_M$ and $I_2$ are identity matrices of dimensions $M$ and $2$,
respectively, and $\lambda_p\ge0$ is the projection regularization parameter. \mbox{For $\lambda_p>0$,}
Eq.~\eqref{eq:projection} is a ridge-regularized null-space filter rather than
an exact orthogonal projection, with
\[
A_t r_t^{\mathrm{proj}}
=
\lambda_p(A_tA_t^\top+\lambda_p I_2)^{-1}A_t\bar u_t .
\]
When $\lambda_p=0$ and $A_tA_t^\top$ is nonsingular, it reduces to the
orthogonal projection onto $\ker(A_t)$. The remaining residual delta-vega
exposure is measured during training and reported in Section~\ref{sec:ablation}.

\mbox{After projection,} the projected vector is scaled if necessary to define
$\tilde r_t=c_t r_t^{\mathrm{proj}}$,
where $c_t=\min\{1,s/\|r_t^{\mathrm{proj}}\|_\infty\}$ when
$r_t^{\mathrm{proj}}\ne0$ and $c_t=1$ otherwise. This keeps the largest absolute coordinate within the residual scale $s$
without applying coordinatewise clipping after projection; finally
$\tilde r_t\leftarrow v_t\odot\tilde r_t$.

We write the projected residual exposure used in training and diagnostics as
$\chi_t^{\mathrm{proj}}=A_t\tilde r_t
=[\Delta_t^{\mathrm{res}},\nu_t^{\mathrm{res}}/c_\nu]^\top$.

The update channel has room to act when active hedge coordinates outnumber
Greek constraints. Let $n_t=\sum_j v_{t,j}$ and let $A_t^{\mathrm{act}}$ be the
active Greek matrix; in the zero-ridge case, the dimension of the null space is
$n_t-\operatorname{rank}(A_t^{\mathrm{act}})$. With two Greek constraints, the
main $M=4$ hedge set typically leaves a two-dimensional null space for the
update to act in.

\subsection{Trust Gate and Hedge Composition}

The scalar trust gate is $a_t=\operatorname{sigmoid}(g_\phi(g_t,\psi_t))$, where $g_\phi$ has parameters $\phi$ and $\psi_t$ summarizes active instrument context. Each active instrument token contains candidate features, the anchor position $q_{t,j}^0$, and the previous residual $\rho_{t-1,j}$. Masked attention contextualizes these tokens, and $\psi_t$ is their masked average. On active rebalance dates $t=0,\ldots,H-1$, the residual correction, composed hedge before position limits, and final hedge are
\begin{equation}
    \rho_t=a_t\tilde r_t,\qquad
    \bar q_t=q_t^0+\rho_t,\qquad
    q_t=v_t\odot\operatorname{clip}(\bar q_t,-q_{\max},q_{\max}) .
\label{eq:finalhedge}
\end{equation}
Terminal liquidation is imposed separately by setting $q_H=0$.
Because $q_t^0$ already satisfies the position limits, $a_t=0$ or
$\tilde r_t=0$ gives $\rho_t=0$ and recovers $q_t=q_t^0$ exactly.

\subsection{Anchor-Relative Training Objective}

The main risk terms control the policy's own tail loss and its tail
underperformance relative to the anchor. For a learned policy $\pi$, let
$\ell^\pi$ be its normalized episode loss and let $\ell^0$ be the normalized
episode loss of the \ls anchor on the same episodes. The excess loss
$\ell^\pi-\ell^0$ is the anchor-relative loss: it measures whether the learned
update worsens the same historical episode relative to the classical hedge. Let
$\mathbb{E}_{\mathrm{ep}}$ average over training episodes and
$\mathbb{E}_{\mathrm{ep},t}=H^{-1}\mathbb{E}_{\mathrm{ep}}\sum_{t=0}^{H-1}$.
The core loss contains
\begin{equation}
\begin{aligned}
\mathcal{L}_{\mathrm{core}}(\pi) ={}& \CVaR_\alpha(\ell^\pi)
+\beta\,\CVaR_\alpha(\ell^\pi-\ell^0)
+\gamma\,\mathbb{E}_{\mathrm{ep}}\big[(\ell^\pi-\ell^0)_+\big] \\
&+\lambda_\rho\mathbb{E}_{\mathrm{ep},t}\|\rho_t\|_2^2
+\lambda_{\mathrm{chg}}\mathbb{E}_{\mathrm{ep}}\sum_{t=0}^{H-1}\|\rho_t-\rho_{t-1}\|_1\\
&+\lambda_A\mathbb{E}_{\mathrm{ep},t}\|\chi_t^{\mathrm{proj}}\|_2^2
+\lambda_g\mathbb{E}_{\mathrm{ep},t}a_t
+\lambda_{\mathrm{aux}}\mathcal{L}_{\mathrm{aux}}.
\end{aligned}
\label{eq:loss}
\end{equation}
Here $\pi$ denotes the learned policy, $\alpha$ is the CVaR confidence level, and $(x)_+=\max\{x,0\}$. The weights $\beta$, $\gamma$, $\lambda_\rho$, $\lambda_{\mathrm{chg}}$, $\lambda_A$, $\lambda_g$, and $\lambda_{\mathrm{aux}}$ are nonnegative hyperparameters, and $\mathcal{L}_{\mathrm{aux}}$ is the auxiliary loss. The $\lambda_\rho$, $\lambda_{\mathrm{chg}}$, and $\lambda_g$ terms penalize residual size, residual turnover, and gate activity, respectively. Both CVaR terms use the Rockafellar--Uryasev minibatch surrogate
\cite{rockafellar2000cvar}, with a learned threshold for policy loss and a
stop-gradient minibatch quantile for paired excess loss. The factor-exposure penalty is applied to $\chi_t^{\mathrm{proj}}$, before the
scalar trust gate, so exposure control is enforced on the projected residual
candidate during training. The actual training objective is
$\mathcal{J}(\pi)=\mathcal{L}_{\mathrm{core}}(\pi)+
\mathcal{L}_{\mathrm{oper}}(\pi)$, where
$\mathcal{L}_{\mathrm{oper}}$ contains fixed operating penalties for mean loss,
transaction cost, turnover, position size, and anchor imitation, together with
a sparsity-promoting log-sum penalty on hedge trades;
Section~\ref{sec:experiments} gives the main values.

$\mathcal{L}_{\mathrm{aux}}$ is the mean Huber loss ($\delta=0.25$) for one-step normalized anchor loss, normalized liability loss, absolute underlying return, and normalized anchor transaction cost. It provides dense supervision for the shared policy representation. Training begins with imitation of \ls and then fine-tunes under the \mbox{CVaR objective.}

\subsection{Training and Evaluation Protocol}

The full procedure is summarized below.
\begin{enumerate}
    \item Build a contract-level option table with exact date, expiration, strike, option type key, midpoint, bid, ask, implied volatility, delta, vega, spread, and liquidity.
    \item Extract daily latent states and fixed implied volatility grid representations using only same-day option information.
    \item Construct episodes and hedge sets under the empirical design protocol. Instrument selection uses only episode-start information, and policy states use only same-day information.
    \item For every rebalance date, compute $q_t^0$ by Eq.~\eqref{eq:lsbase}; for \model, compute the projected residual candidate by Eq.~\eqref{eq:projection}, apply the trust gate, and form the hedge by Eq.~\eqref{eq:finalhedge}.
    \item Select learned policies on validation data using the model-specific risk
    and feasibility rules in Section~\ref{sec:experiments}, then report test
    metrics using historical quote-marked P\&L.
\end{enumerate}
At each rebalance date, the policy state and transaction marks are taken from
the same end-of-day snapshot. The backtest interprets the action as an immediate
end-of-day rebalance and does not model intraday execution latency.

\section{Empirical Design}
\label{sec:experiments}

\paragraph{Data.}
We use OptionMetrics IvyDB US end-of-day SPX option-chain data from 2018--2025 with bids, asks, implied volatilities, strikes, expirations, and option type flags. We retain European-style, PM-settled contracts with valid bid-ask quotes and positive implied volatility. Relative spread is $(\mathrm{ask}-\mathrm{bid})/\mathrm{mid}$, where $\mathrm{mid}$ is the quote midpoint. Liability candidates require bid $\ge0.10$ and relative spread $\le0.30$; all contract-path marks require bid $\ge0.05$ and relative spread $\le0.50$. Delta and vega are recomputed from the midquote-implied volatility used in the hedging table. Path marks require log-moneyness $k\in[-0.60,0.60]$, and quote-set preprocessing uses $k\in[-0.30,0.30]$. Auxiliary data include the underlying index close, zero-coupon yield curve, dividend yield curve, VIX, and VXV. Splits are chronological: 2018--2021 for training, 2022 for validation, and 2023--2025 for testing.
\paragraph{Episodes.}
We evaluate three liability families: ATM call, 25-delta put, and ATM straddle. Liabilities target 30 days to maturity within a $\pm 10$-day window; ATM contracts minimize absolute log-moneyness, and put liabilities minimize distance to delta $-0.25$. Each episode has horizon $H=5$ trading days and stride five in the main results. For each test family, this gives 133 test episodes. The main specification uses $M=4$ instruments, cost levels $1,2,5$ bps, and seeds $1,42,2026$.

\paragraph{Hedge instrument selection.}
The underlying is always included. After excluding the liability contract or its straddle legs, we form 30-day candidates from ATM, 10-delta, and 25-delta calls and puts plus ATM straddles, and 60-day candidates from 25-delta calls and puts plus ATM straddles. Non-underlying candidates are ranked by start-date Black--Scholes vega divided by $(\text{relative spread}+10^{-4})$, and the top three are retained; episodes require at least three active hedge coordinates.

\paragraph{Baselines.}
All baselines use the same episodes, available hedge instruments, historical
marks, and transaction-cost accounting as \model.
Classical baselines include \textsc{SmiledDelta}, \textsc{NoTradeDelta},
\textsc{GreedyDeltaVega}, and \ls. These are, respectively, a smile-implied
delta hedge, a validation-selected no-trade delta hedge, a myopic hedge that
reduces current delta-vega mismatch, and the least-squares delta-vega anchor in
Eq.~\eqref{eq:lsbase}.
The recent comparators are \textsc{IVGrid-HedgeSet}, which uses a fixed
$16\times21$ grid over maturity and log-moneyness, with an observation-mask
channel, and shares the \ls-anchored factor-neutral update architecture;
\textsc{NTB-LS}, which learns no-trade-band control around \ls;
\textsc{CVaR-HedgeSet}, an unanchored latent-state CVaR policy; and
\textsc{QiaoResidual-LS}, a plain anchored residual learner adapted to our
hedge-set protocol. \textsc{QiaoResidual-LS}
keeps the same \ls anchor but omits factor-neutral projection, trust gating,
anchor-relative CVaR training, and auxiliary risk supervision. Together, these learned comparators separate state representation, the added
control stack, trading-band control, and unanchored tail-risk learning.

\paragraph{Leakage controls.}
Episodes crossing data splits are discarded. Liability and hedge contracts are
fixed by exact keys at episode start and retained only when quoted on all
$H+1$ dates, which rules out mid-episode substitution. Of the 383 windows eligible at episode start for each liability family, 382
are retained; the only exclusion is a training window that fails the
complete-path requirement. This complete-path
restriction may favor more persistent and liquid contracts. Policy normalizers
and regime cutpoints use training data only; test episodes do not affect
hyperparameters, model selection, or stopping.

\begin{table*}[htp]
\centering
\small
\caption{Main quote-marked test results. Losses and transaction costs (TC) are normalized by $\bar L_0=\max\{L_0,1\}$. Lower is better.}
\label{tab:maincost2}
\begin{tabular*}{\textwidth}{@{\extracolsep{\fill}}llrrrrrr@{}}
\toprule
Family & Model & Mean & CVaR$_{95}$ & CVaR$_{99}$ & WCVaR$_{95}$ & TC & Turnover \\
\midrule
\multirow{5}{*}{ATM call}
& \model & 0.0020 & \textbf{0.0945} & \textbf{0.1282} & \textbf{0.1015} & 0.0263 & 2.105 \\
& \ls & 0.0030 & 0.1138 & 0.1601 & 0.1321 & 0.0269 & 2.179 \\
& GreedyDeltaVega & -0.0041 & 0.1633 & 0.2636 & 0.2109 & 0.0245 & 1.890 \\
& SmiledDelta & -0.0104 & 0.3682 & 0.6365 & 0.5555 & 0.0176 & 1.318 \\
& NoTradeDelta & -0.0097 & 0.3752 & 0.6402 & 0.5592 & 0.0175 & 1.305 \\
\midrule
\multirow{5}{*}{25-delta put}
& \model & 0.0421 & \textbf{0.4138} & \textbf{0.8568} & \textbf{0.6971} & 0.0362 & 1.412 \\
& \ls & 0.0436 & 0.4330 & 0.8800 & 0.7193 & 0.0368 & 1.421 \\
& GreedyDeltaVega & 0.0454 & 0.5042 & 0.9998 & 0.8346 & 0.0343 & 1.217 \\
& SmiledDelta & 0.0326 & 0.8658 & 1.8153 & 1.5405 & 0.0191 & 0.660 \\
& NoTradeDelta & 0.0321 & 0.8926 & 1.7167 & 1.4652 & 0.0168 & 0.579 \\
\midrule
\multirow{5}{*}{ATM straddle}
& \model & 0.0141 & \textbf{0.1177} & \textbf{0.2138} & \textbf{0.1577} & 0.0144 & 2.311 \\
& \ls & 0.0136 & 0.1319 & 0.2404 & 0.1798 & 0.0141 & 2.317 \\
& GreedyDeltaVega & 0.0106 & 0.1768 & 0.3211 & 0.2422 & 0.0118 & 1.903 \\
& SmiledDelta & 0.0048 & 0.3942 & 0.7034 & 0.5965 & 0.0054 & 0.825 \\
& NoTradeDelta & 0.0051 & 0.3941 & 0.7070 & 0.5947 & 0.0052 & 0.807 \\
\bottomrule
\end{tabular*}
\vspace{-1mm}
\end{table*}
\begin{figure*}[htp]
\centering
\begin{minipage}[t]{0.49\textwidth}
    \centering
    \includegraphics[width=\linewidth]{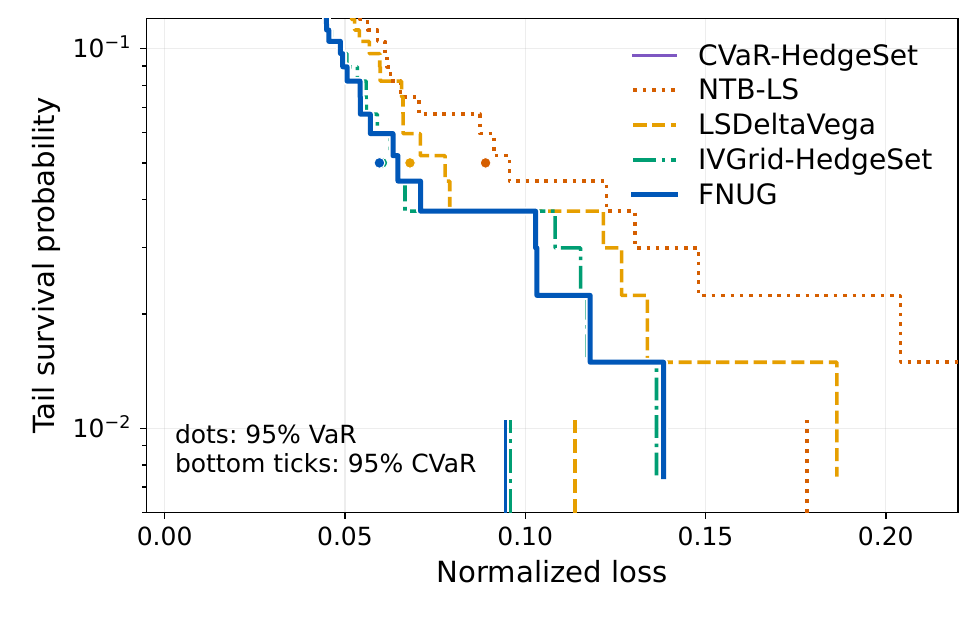}
    \vspace{-2mm}
    \centerline{\small (a) Zoomed right-tail survival}
\end{minipage}
\hfill
\begin{minipage}[t]{0.49\textwidth}
    \centering
    \includegraphics[width=\linewidth]{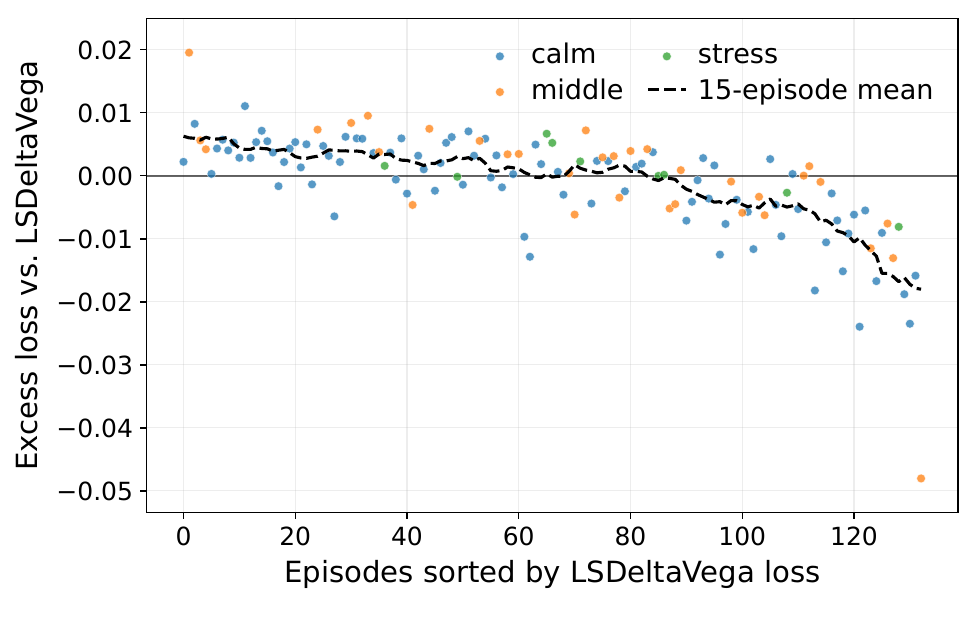}
    \vspace{-2mm}
    \centerline{\small (b) Paired excess loss against \ls}
\end{minipage}
\vspace{-1mm}
\caption{Tail and anchor-relative evidence for ATM call liabilities at 2 bps and seed 42. Panel (a) shows the zoomed right-tail survival curve of normalized losses. Panel (b) plots paired excess loss, $\ell_i^{\model}-\ell_i^{\ls}$, after sorting episodes by \ls loss. Colors denote train-calibrated regimes; the dashed line is a 15-episode moving average over this ranking. Negative values favor \model.}
\Description{Two panels. The first panel shows a zoomed right-tail survival curve of normalized loss with 95 percent VaR dots and 95 percent CVaR bottom ticks. The second panel shows paired excess losses of FNUG relative to LSDeltaVega across test episodes sorted by the LSDeltaVega loss, with colors denoting train-calibrated regimes and a dashed 15-episode moving average over the LS-loss ranking.}
\label{fig:tail_excess}
\vspace{-2mm}
\end{figure*}

\paragraph{Training protocol.}
All learned hedging policies are trained on the train split and selected on validation data. The main \model uses $\alpha=0.95$, a frozen set encoder with latent dimension $d_z=16$, hedge-policy width 96, three hidden layers, 10 imitation epochs, batch size 48, residual scale $s=0.10$, $q_{\max}=3.0$, $c_\nu=100$, and projection regularization parameter $\lambda_p=10^{-4}$. The LS regularizer $R_t$ is diagonal with $[R_t]_{jj}=10^{-3}+0.05\,h_{t,j}/\bar L_0$. The main loss uses $\beta=0.50$, $\gamma=0.25$, $\lambda_\rho=0.05$,
$\lambda_{\mathrm{chg}}=0.02$, $\lambda_A=0.10$, $\lambda_g=0.003$, and
$\lambda_{\mathrm{aux}}=0.05$. Auxiliary targets are one-step anchor loss,
liability loss, absolute underlying return, and anchor TC. During the imitation warm start, the anchor-imitation weight is $1.0$; the
weights on turnover, position size, and the log-sum trade penalty are $0.05$,
$0.01$, and $0.01$, respectively. During CVaR fine tuning, the weights for episode mean normalized loss,
normalized total TC, turnover, mean squared position, the log-sum trade penalty
$\sum_j\log(1+|q_{t,j}-q_{t-1,j}|/10^{-3})$, and anchor imitation
$\|q_t-q_t^0\|_2^2$ are $0.15$, $0.05$, $0.02$, $0.001$, $0.002$, and $0.02$. The position and log-sum trade penalties are averaged over episode dates,
while P\&L and TC terms are normalized by $\bar L_0$. Optimization uses AdamW (learning rate $3\times10^{-4}$, weight decay $10^{-4}$), cosine decay, unit gradient clipping, at most 250 epochs, and patience 35. The trust-gate bias is $-1.0$. Each liability-family, transaction-cost, and seed cell trains a separate learned
policy; the global architecture and loss-hyperparameter configuration is held
constant across these cells. For final selection, \model first requires
validation excess CVaR$_{95}\le0.008$ and residual-exposure caps of $10^{-4}$
and then minimizes
CVaR$_{95}+0.25$CVaR$_{99}+0.25\mathrm{WCVaR}_{95}$. \mbox{Learned comparators are selected}
by their validation scores and otherwise use the same split, cost
protocol, and optimization discipline.

\begin{figure*}[t]
\centering
\includegraphics[width=0.95\textwidth]{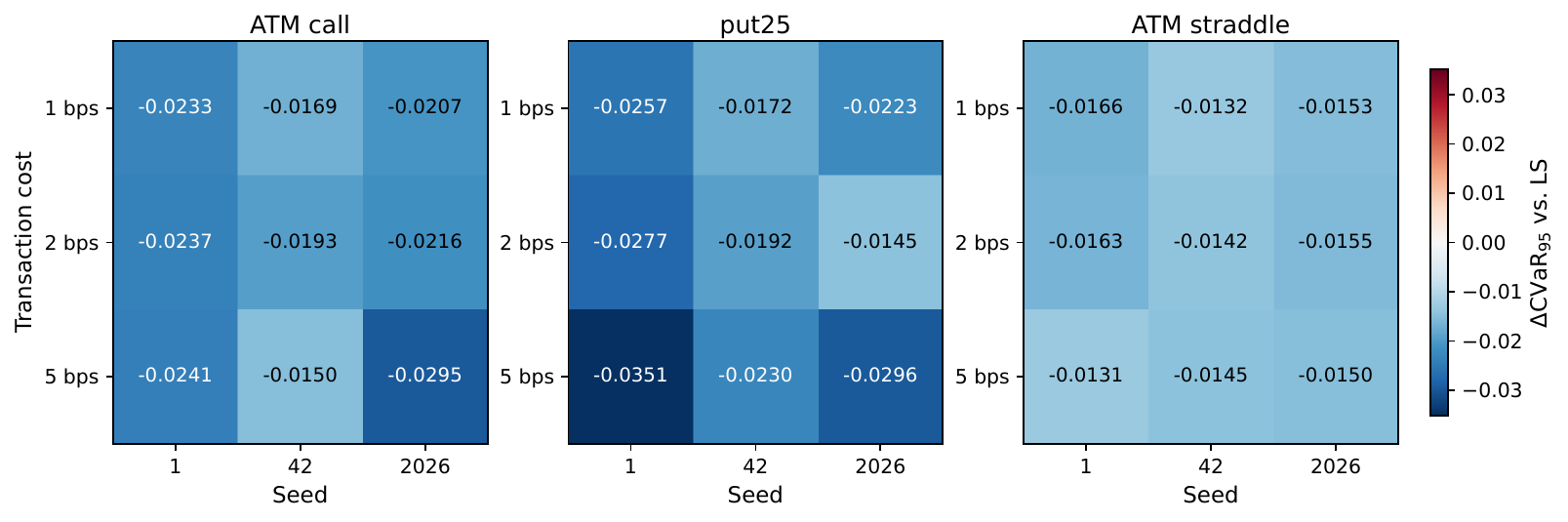}
\vspace{-1mm}
\caption{Cost and seed robustness across liability families. Each heatmap entry reports $\mathrm{CVaR}_{95}(\model)-\mathrm{CVaR}_{95}(\ls)$; negative values favor \model. Rows are transaction costs and columns are random seeds. For each family-cost pair, \ls is deterministic on the fixed episode set, so the same LS value is used across seed columns.}
\Description{Three heatmaps for ATM call, 25-delta put, and ATM straddle liabilities. Rows are transaction costs, columns are random seeds, and entries are CVaR95 differences between FNUG and LSDeltaVega. Blue negative entries favor FNUG.}
\label{fig:cost_seed}
\vspace{-2mm}
\end{figure*}

\paragraph{Statistical comparisons.}
We use a centered, two-sided paired bootstrap over episodes with 2,000
resamples for broad model comparisons \cite{efron1993bootstrap}. The ATM-call, 2-bps,
seed-42 cell is the focal comparison: 2 bps is the middle cost level and seed
42 is the default seed; the remaining 26 cells are robustness checks. For this
CVaR$_{95}$ comparison, we also use a paired moving-block
bootstrap (MBB) with 10,000 resamples on date-ordered episodes
\cite{kunsch1989jackknife} to account for serial dependence in episode losses
across adjacent start dates, applying the same overlapping blocks to both
models and recomputing CVaR in each draw. The focal block length is five episodes, about one trading month at stride
five; lengths three and ten check whether the conclusion depends on block
length. MBB
intervals are percentile 95\% confidence intervals and use the same two-sided
centered p-value rule. Negative differences favor \model. Because each test
family contains 133 episodes, empirical CVaR$_{99}$ depends on the worst one
to two episodes. We therefore treat CVaR$_{99}$ as directional extreme-tail
evidence and use CVaR$_{95}$, which averages roughly the worst seven episodes,
as the primary tail metric. When reporting bootstrap differences, $D$ denotes
the first method minus the comparator.

\section{Results}
\label{sec:results}

\subsection{Primary Historical Hedging Results}

Table~\ref{tab:maincost2} reports the core 2-bps, seed-42 results. Relative to
\ls, \model lowers CVaR$_{95}$ by 16.9\% for ATM calls, 4.4\% for 25-delta
puts, and 10.8\% for ATM straddles. The main effect is tail-risk reshaping
rather than higher trading intensity: turnover is no higher than \ls in any
liability family, normalized TC differs from \ls by at most 0.0006, and
mean-loss differences are small and mixed.

Figure~\ref{fig:tail_excess} shows the tail effect at two resolutions:
Panel~(a) visualizes it at the survival-curve scale, with the \model loss tail
sitting below \ls near and beyond the 95\% quantile, while Panel~(b) displays
paired excess losses over the realized \ls-loss ranking.

For the ATM-call primary metric, the five-episode MBB gives $D=-0.0193$,
a 95\% confidence interval from -0.0309 to -0.0093,
and $p=0.0020$; the corresponding confidence intervals for block lengths
three and ten also lie below zero. The CVaR$_{99}$ point-estimate reduction is 0.0319; worst-regime CVaR$_{95}$
also improves by 0.0306.

\begin{table}[!b]
\centering
\small
\setlength{\tabcolsep}{3pt}
\caption{Fixed-grid, anchored-residual, and modern baselines for ATM call liabilities
at 2 bps and seed 42. Exc$_{95}$ is paired-underperformance CVaR; it is zero for \ls by definition.}
\label{tab:modern}

\begin{tabular*}{\linewidth}{@{\extracolsep{\fill}}lrrrrr}
\toprule
Model & CVaR$_{95}$ & CVaR$_{99}$ & WCVaR$_{95}$ & Exc$_{95}$ & Turnover \\
\midrule
\model & \textbf{0.0945} & 0.1282 & 0.1015 & 0.0102 & 2.105 \\
\textsc{IVGrid-HedgeSet} & 0.0959 & \textbf{0.1268} & 0.1015 & 0.0098 & 2.139 \\
\textsc{QiaoResidual-LS} & 0.1192 & 0.1412 & 0.1198 & 0.0274 & 2.192 \\
\ls & 0.1138 & 0.1601 & 0.1321 & 0.0000 & 2.179 \\
\textsc{NTB-LS} & 0.1781 & 0.3295 & 0.3014 & 0.0877 & 1.958 \\
\textsc{CVaR-HedgeSet} & 0.6490 & 0.9555 & 0.9555 & 1.1341 & 0.806 \\
\bottomrule
\end{tabular*}
\vspace{-1mm}
\end{table}

\subsection{Fixed-Grid and Anchored-Residual Comparisons}

Table~\ref{tab:modern} compares \model to modern deep or structural hedging
baselines and to the closest anchored-residual comparator in the primary
ATM-call setting with 2 bps transaction costs. Across the 27 matched IVGrid
evaluations, \model has lower CVaR$_{95}$ in 22 settings, with an average
difference of -0.0064. The primary fixed-grid comparison is not decisive: the
five-episode MBB gives $D=-0.0014$, a confidence interval of
$[-0.0095,0.0059]$, and $p=0.6719$, with the same conclusion for block lengths
three and ten. Relative to this strong fixed-grid competitor, \model delivers
lower turnover (2.105 versus 2.139) and lower transaction cost (0.02634 versus
0.02659) in the displayed setting; paired bootstrap supports both
differences ($p<0.001$ and $p=0.0005$, respectively).
Thus, IVGrid gives comparable primary tail risk in the focal cell, while
\model trades less and has a more favorable descriptive cross-setting
CVaR$_{95}$ pattern.

Against \textsc{QiaoResidual-LS}, the closest residual-learning comparator,
the primary CVaR$_{95}$ improvement is supported by the five-episode MBB
with $D=-0.0247$, a 95\% confidence interval from -0.0344 to -0.0066,
and $p=0.0018$; block lengths three and ten give the same conclusion. \textsc{NTB-LS} reduces
trading but has worse tail losses, and the unanchored \textsc{CVaR-HedgeSet}
performs poorly out of sample under the same quote-marked protocol.

\subsection{Robustness Across Costs and Seeds}

Figure~\ref{fig:cost_seed} reports
$\mathrm{CVaR}_{95}(\model)-\mathrm{CVaR}_{95}(\ls)$ across costs, seeds, and
liability families. All 27 entries are negative, with average differences of
-0.0216 for ATM calls, -0.0238 for puts, and -0.0149 for straddles, reducing
the likelihood that the result is driven by a particular seed or cost
assumption. A fixed local sensitivity audit perturbs anchor-risk and nonstructural
soft-regularization weights around the final configuration to check that the
gain does not hinge on exact loss-weight choices; the audit is separate from
model selection, and all 12 perturbed runs remain below \ls in CVaR$_{95}$. Across all 27 \model evaluation cells, the final position
limits never bind; projected residual delta and scaled-vega exposures have
maxima of $5.15{\times}10^{-6}$ and $4.74{\times}10^{-7}$, respectively.

To assess statistical support for the average improvement,
Table~\ref{tab:aggregate_mbb} reports $\bar D$, the mean of
the CVaR$_{95}$ differences $D$ (\model minus the comparator)
over the 27 combinations of liability family, cost, and seed.
Each combination receives equal weight. Each MBB sample uses
the same blocks of consecutive episodes for all settings;
CVaR$_{95}$ is recomputed for each model before averaging
the differences.

\begin{table}[htp]
\centering
\small
\setlength{\tabcolsep}{2pt}
\caption{Across 27 settings, counts indicate lower \model CVaR$_{95}$
point estimates. $\bar D$ is the mean CVaR$_{95}$ difference
(\model minus the comparator) over these settings. MBB uses blocks of
five episodes and 95\% percentile confidence intervals (CIs).
$p_{\mathrm H}$ denotes the $p$ value after Holm adjustment
for the three baseline comparisons.}
\label{tab:aggregate_mbb}
\begin{tabular*}{\linewidth}{@{\extracolsep{\fill}}lrrrr}
\toprule
Comparator & \shortstack{Lower\\CVaR$_{95}$} &
$\bar D$ & 95\% CI & $p_{\mathrm H}$ \\
\midrule
\ls
& 27/27 & $-0.0201$ & $[-0.0340,-0.0087]$ & \textbf{0.0342} \\
IVGrid
& 22/27 & $-0.0064$ & $[-0.0157,0.0005]$ & 0.1904 \\
Qiao-LS
& 26/27 & $-0.0210$ & $[-0.0443,0.0122]$ & 0.1904 \\
\bottomrule
\end{tabular*}
\par\vspace{2pt}
\raggedright
IVGrid: \textsc{IVGrid-HedgeSet}; Qiao-LS: \textsc{QiaoResidual-LS}.
\end{table}

With blocks of five episodes, the average reduction in CVaR$_{95}$
relative to \ls is significant after adjustment using Holm's method
for the three baseline comparisons \cite{holm1979simple}. The confidence
intervals for the mean differences relative to \textsc{IVGrid-HedgeSet}
and \textsc{QiaoResidual-LS} include zero. Blocks of three and ten
episodes give the same conclusions.

\subsection{Ablation and Exposure Evidence}
\label{sec:ablation}

Table~\ref{tab:ablation} reports a three-seed component audit for the
ATM-call, 2-bps setting. The no-factor-neutral variant removes the
projection and factor-exposure penalty. For this variant, we select
checkpoints by validation score without feasibility filtering.
The no-trust-gate and no-auxiliary-risk variants fix $a_t=1$ and set
$\lambda_{\mathrm{aux}}=0$, respectively. All variants otherwise use
the same operating-penalty settings.

The no-factor-neutral variant shows the largest degradation in this audit:
it raises CVaR$_{95}$ from 0.0922 to
0.1106 and increases residual Greek exposures by several orders of magnitude.
Removing the scalar trust gate $a_t$ or auxiliary supervision changes tail
risk only modestly, suggesting that these components are secondary in this
ATM-call audit. 

\begin{table}[htp]
\centering
\small
\setlength{\tabcolsep}{2.3pt}
\renewcommand{\arraystretch}{1.08}
\caption{ATM-call component evidence at 2 bps, averaged over seeds
$1,42,2026$. Exc$_{95}$ is paired-underperformance CVaR; residual Greek
columns report mean absolute projected exposures from $A_t\tilde r_t$, and
Trust is the mean gate value.}
\label{tab:ablation}
\begin{tabular*}{\linewidth}{@{\extracolsep{\fill}}lrrrrrrr}
\toprule
Model & CVaR$_{95}$ & CVaR$_{99}$ & WCVaR$_{95}$ & Exc$_{95}$ & $|\Delta^{\mathrm{res}}|$ & $|\nu^{\mathrm{res}}|/c_\nu$ & Trust \\
\midrule
\model & 0.0922 & 0.1258 & 0.1005 & 0.0118 & $2.4{\times}10^{-6}$ & $2.0{\times}10^{-7}$ & 0.695 \\
Qiao-LS & 0.1146 & 0.1505 & 0.1422 & 0.0387 & $1.1{\times}10^{-2}$ & $2.3{\times}10^{-1}$ & -- \\
No FN & 0.1106 & 0.1520 & 0.1317 & 0.0322 & $3.9{\times}10^{-2}$ & $4.9{\times}10^{-1}$ & 0.318 \\
No gate & 0.0939 & 0.1262 & 0.1000 & 0.0115 & $3.6{\times}10^{-6}$ & $2.5{\times}10^{-7}$ & 1.000 \\
No Aux & 0.0932 & 0.1260 & 0.1003 & 0.0110 & $2.6{\times}10^{-6}$ & $2.3{\times}10^{-7}$ & 0.692 \\
LS only & 0.1138 & 0.1601 & 0.1321 & 0.0000 & 0 & 0 & -- \\
\bottomrule
\end{tabular*}
\par\vspace{2pt}
\raggedright
Qiao-LS: \textsc{QiaoResidual-LS}; FN: factor-neutral control;
Aux: auxiliary risk; LS: \ls.
\vspace{-1mm}
\end{table}

To check whether the component comparisons depend on model selection,
we reselect \model and the three ablation variants from the training
runs used in Table~\ref{tab:ablation}. All four models use the
composite validation score originally used for the no-factor-neutral
variant, with identical weights and no validation thresholds on
excess CVaR$_{95}$ or residual Greek exposure. The score definition
and fixed weights are available in the code repository listed under
Code availability. We then compare the selected models on the test
episodes using paired MBB, applying the same blocks of consecutive
episodes to both compared models and all three seeds in each sample.
We use blocks of five episodes for the main analysis, with lengths
three and ten as sensitivity checks.

Table~\ref{tab:matched_selection} reports mean CVaR$_{95}$ and
bootstrap comparisons of \model with the three ablation variants
under the common selection rule. \model has 18.7\% lower mean
CVaR$_{95}$ than the no-factor-neutral variant. The difference is
significant after adjustment using Holm's method for the three
component comparisons. The conclusions are unchanged across the
tested block lengths. The no-trust-gate variant has a lower
CVaR$_{95}$ point estimate than \model, while the confidence
intervals for the no-trust-gate and no-auxiliary-risk comparisons
both include zero.

\begin{table}[h]
\centering
\small
\setlength{\tabcolsep}{2pt}
\caption{ATM-call component comparison at 2 bps, with selection by
the recorded validation score and no feasibility thresholds.
CVaR$_{95}$ is averaged over seeds $1,42,2026$; $\bar D$ is
the mean CVaR$_{95}$ difference over these seeds
(\model minus each variant). MBB uses blocks of five episodes
and 95\% percentile CIs. $p_{\mathrm H}$ denotes the $p$ value
after Holm adjustment for the three component comparisons.}
\label{tab:matched_selection}
\begin{tabular*}{\linewidth}{@{\extracolsep{\fill}}lrrrr}
\toprule
Model & CVaR$_{95}$ & $\bar D$ & 95\% CI & $p_{\mathrm H}$ \\
\midrule
\model
& 0.0899 & -- & -- & -- \\
No FN
& 0.1106 & $-0.0207$ & $[-0.0325,-0.0100]$ & \textbf{0.0009} \\
No gate
& 0.0867 & $0.0033$ & $[-0.0023,0.0093]$ & 0.2544 \\
No Aux
& 0.0920 & $-0.0021$ & $[-0.0047,0.0003]$ & 0.1636 \\
\bottomrule
\end{tabular*}
\end{table}

\section{Conclusion}

We introduced \model as a controlled policy-improvement framework for option
hedging with irregular quote sets. When active instruments outnumber first-order constraints, \ls resolves the
resulting indeterminacy in hedge composition through ridge and spread
penalties. \model instead turns those degrees of freedom into a learned decision space, using anchor-relative tail risk to select bounded, gated refinements of
the classical hedge. Historical SPX results show lower tail risk than \ls and a plain
residual learner without higher trading intensity. Within this framework, the quote-set and fixed-IV-grid policies deliver
comparable primary tail risk in the focal comparison. The strongest evidence
points to the factor-neutral update design; the quote-set policy is
descriptively favored, while an encoder-specific advantage remains
unestablished.

The no-factor-neutral variant shows the largest deterioration among the tested
variants. Projected residual delta and scaled-vega exposures are of order
$10^{-6}$ and $10^{-7}$, respectively, indicating that the gain is achieved
by reallocating positions across hedge instruments while preserving
first-order control, not by relaxing it. The trust gate and auxiliary task have smaller incremental effects in this
audit, while the respective roles of higher-order, dynamic, and liquidity
channels in the gain remain to be disentangled.

This interpretation yields a testable hypothesis: gains should increase with
the active null-space dimension and diminish when gamma is added as a third
Greek constraint. Future work can test this hypothesis and extend the
framework to single-name options, less liquid markets, intraday hedging,
0DTE contracts, and live execution with a tradable underlying proxy.

\paragraph{Code availability.}
Code and derived analysis outputs are available at
\url{https://github.com/TenghanZhong/Fnug_code}.

\balance
\bibliographystyle{ACM-Reference-Format}
\bibliography{references}

\end{document}